# Atmospheric blocking steers atmospheric rivers poleward and fuels polar warm extremes

**Yuan-Bing Zhao[1], Lei Wang[1] and Michael Battalio[2]**

[1] Department of Earth, Atmospheric and Planetary Sciences, Purdue University; West Lafayette, Indiana 47907, USA.

[2] Department of Earth and Planetary Sciences, Yale University; New Haven, CT 06511, USA.

Corresponding author: Yuan-Bing Zhao (zhao1550@purdue.edu); Lei Wang (leiwang@purdue.edu)

## Abstract

Atmospheric blocking reorganizes heat and moisture transport across the extratropics, yet how it redirects atmospheric rivers (ARs) and shapes high-latitude temperature extremes remains poorly understood. Using ERA5 and a global AR catalog for 1979-2019, we investigate blocking-related AR and temperature variability across both hemispheres and seasons. Blocking systematically shifts AR occurrence poleward, increasing its frequency by more than 50% poleward of major blocking regions while decreasing it by more than 50% equatorward. As blocks develop, zonally integrated poleward moist static energy transport strengthens, with winter increases exceeding 0.5 PW. AR occurrence peaks near blocking maturity on the poleward flank, while surface warming peaks later and persists into decay. In both hemispheres during winter, warming exceeds 4 K, and the $99^{th}$-percentile warm extremes occur more than four times as frequently as climatology. Across individual blocking events, accumulated AR-blocking overlap is consistently correlated with accumulated poleward-sector warming ($r$ = 0.53-0.63). Events with greater AR overlap exhibit stronger and more persistent warming, with mean peak anomalies reaching approximately 6 K in both hemispheres. Our findings identify blocking-AR interactions as a key link between midlatitude circulation and polar warm extremes.

## 1 Introduction

Atmospheric blocks are persistent, large-amplitude circulation patterns that interrupt the prevailing westerlies and slow the eastward propagation of weather systems. Blocking is a major source of temperature variability and is closely associated with prolonged warm and cold extremes (Woollings et al., 2018; Kautz et al., 2022; Wang et al., 2026). In summer, subsiding air within a blocking anticyclone warms through adiabatic compression, while reduced cloud cover allows sustained shortwave heating of the surface; land-atmosphere feedbacks can reinforce both processes (Pfahl & Wernli, 2012; Kautz et al., 2022). Many hot extremes therefore occur over or near the blocking center, although their specific location depends on the position of the block (Sousa et al., 2018; Kautz et al., 2022). The influence of blocking on temperature, however, need not remain co-located with the block. In winter, intense moisture intrusions into the Arctic often follow the poleward flow on the western flank of a blocking ridge (Woods et al., 2013). Blocking over the Urals or Scandinavia also precedes many of the strongest winter warm events in the high Arctic (Murto et al., 2022). By deflecting storm tracks and reorganizing heat and moisture transport, does blocking systematically favor warm extremes on its poleward flank in both hemispheres? If so, how does the heat get there?

Atmospheric rivers (ARs) offer a possible pathway between blocking and remote temperature changes. These narrow corridors of intense water-vapor transport carry a substantial fraction of the extratropical poleward moisture flux (Zhu & Newell, 1998; Guan & Waliser, 2015; Nash et al., 2018). ARs deliver large amounts of moisture over short periods and frequently produce extreme precipitation and flooding upon landfall (Ralph & Dettinger, 2012; Chen et al., 2018). At high latitudes, AR-related precipitation often falls as snow and can contribute substantially to snow accumulation and the positive surface mass balance of polar ice sheets (Gorodetskaya et al., 2014; Nash et al., 2018; Wille et al., 2021, 2025; Wang et al., 2024). Beyond their hydroclimatic effects, ARs also have substantial effects on temperature, particularly at high latitudes. ARs are commonly accompanied by poleward warm-air advection, while the associated increases in water vapor and cloud cover enhance downward longwave radiation and produce rapid warming. These processes can trigger ice-sheet surface melt, delay sea-ice formation, and accelerate sea-ice loss in polar regions (Baggett et al., 2016; Francis et al., 2020; Maclennan et al., 2022; Zhang et al., 2023; Ma et al., 2024; Scholz & Lora, 2024; Wille et al., 2025; Zhang et al., 2025; Gong et al., 2025; Kolbe et al., 2026; Wang et al., 2026).

Previous studies have shown that blocking can reorganize AR pathways. In the North Pacific, subarctic blocking can shift the storm track equatorward and alter the probability of AR landfall along the U.S. West Coast (Benedict et al., 2019). In the North Atlantic-European sector, blocked weather regimes divert moisture transport and ARs around the anticyclone, redistributing AR occurrence and associated precipitation extremes (Pasquier et al., 2019). In East Antarctica, ARs preferentially occur during weather regimes in which blocking ridges channel heat and moisture poleward from lower latitudes (Pohl et al., 2021). Such reorganization of atmospheric transport can also produce remote temperature effects. A sequence of cyclones encountering a blocking anticyclone established intense poleward warm-air transport during an extreme Arctic winter warming event (Binder et al., 2017), while blocking over the Barents Sea sector can steer heat and moisture into the Arctic and regulate regional warming (You et al., 2022). More recently, Zhai et al. (2026) linked record-breaking winter warming over the Antarctic Peninsula to Drake Passage blocking and an enhanced Amundsen Sea Low, which favored frequent AR landfalls and associated heat and moisture transport. It remains unclear whether the poleward redirection of ARs is a general response to blocking across both hemispheres and seasons, how the associated energy transport and temperature responses evolve through the blocking life cycle, and whether greater AR activity is linked to stronger high-latitude warming across individual blocking events.

Moist static energy (MSE) combines sensible heat, potential energy, and latent energy associated with water vapor. Its meridional transport offers a complementary way to quantify how blocking reorganizes atmospheric heat and moisture transport. At 70°N, most AR detection algorithms indicate that ARs account for a larger share of poleward MSE transport than their frequency alone would suggest, although the estimated contribution varies across algorithms (Zhang et al., 2026). Regional studies demonstrate that blocking can redirect ARs (Benedict et al., 2019; Pasquier et al., 2019), while AR-related warm-air advection, water vapor, and clouds can raise surface temperature through heat transport and enhanced downward longwave radiation (Ma et al., 2024; Scholz & Lora, 2024). Blocking can also warm the surface through subsidence and other local processes (Pfahl & Wernli, 2012). Lingering uncertainty remains around how blocking-induced changes in poleward MSE transport are connected to AR redistribution and high-latitude warming, particularly their different timing during the blocking life cycle. Additionally, the extent to which accumulated AR–blocking overlap is associated with event-to-event differences in warming remains poorly understood. We focus on 2-m air temperature (T2m) to characterize the near-surface thermal response, while vertically integrated MSE transport provides a complementary measure of atmospheric heat and moisture redistribution. Together, these diagnostics connect large-scale atmospheric transport with its associated surface temperature response.

Here, we examine how blocking modulates ARs and their associated temperature response across both hemispheres and seasons. We first establish the geographical distribution of blocking-related changes in AR occurrence, surface temperature, and warm extremes, highlighting responses at high latitudes. We then use blocking life-cycle composites to examine the temporal relationships among meridional MSE transport, AR occurrence, and temperature, including the delayed warming response. Finally, event-level analyses quantify the relationship between accumulated AR-blocking overlap and the magnitude of poleward-sector warming. Together, these analyses link the high-latitude temperature footprint of blocking to the timing and strength of its AR-related response.

## 2 Methods

### 2.1 Blocking Detection

Atmospheric blocking is identified from local wave activity (LWA) calculated using daily 500-hPa geopotential height, following Liu and Wang (2025). At each longitude and time, the maximum anticyclonic LWA over latitude is determined separately for each hemisphere. The median of these maxima defines a fixed hemispheric threshold, and spatially connected regions exceeding this threshold are identified as candidate blocks. Candidates must span at least 15° in longitude and persist for at least five consecutive days. Their centers may move by no more than 18° in longitude and 13.5° in latitude between consecutive days. Further details are provided in the Supplementary Information.

Analyses are performed separately for the Northern Hemisphere (NH) and Southern Hemisphere (SH) in December-January-February (DJF) and June-July-August (JJA). Blocking events are assigned to a season based on their peak dates, with events spanning seasonal boundaries retained in their entirety. During 1979-2019, when all datasets used in this study are available, we identified 258 NH winter, 91 NH summer, 183 SH winter, and 146 SH summer blocking events.

### 2.2 Surface Air Temperature Anomalies and Warm Extremes

We use daily 2-m air temperature (T2m) to quantify the near-surface temperature response to blocking and AR activity. T2m anomalies are calculated at each grid point by first removing the linear trend from the daily time series and then subtracting the corresponding calendar-day climatology for 1979-2019. A warm extreme is defined at each grid point as daily T2m exceeding the local season-specific (DJF or JJA) 99th-percentile threshold for 1979-2019. By construction, warm extremes occur on 1% of days in each season at each grid point.

## 2.3 Moist Static Energy Transport

Moist static energy (MSE) is calculated as $h = c_pT + gz + L_vq$, where $h$ is MSE per unit mass, $c_p$ is the specific heat capacity of dry air at constant pressure, $T$ is air temperature, $g$ is gravitational acceleration, $z$ is geopotential height, $L_v$ is the latent heat of vaporization, and $q$ is specific humidity. The terms $c_pT$, $gz$, and $L_vq$ represent sensible, potential, and latent energy, respectively. Meridional MSE transport is calculated following Shaw et al. (2018) using the mass-corrected meridional wind (Trenberth, 1991).

## 2.4 Blocking-Conditioned Diagnostics

Following the conditional-frequency approach of Liu and Wang (2024), we compare the frequencies of ARs and warm extremes on blocking days with their respective seasonal climatologies. For each local season, we calculate two complementary metrics for $X$ at every grid point. The blocking-conditioned frequency, $P(X \mid \text{blocking}) = N(X \cap \text{blocking})/N(\text{blocking})$, measures how often $X$ occurs on blocking days. The conditional relative change, $[P(\mathrm{X} \mid \text{blocking}) - P(X)]/P(X)$, measures the fractional change in the occurrence probability of $X$ during blocking relative to its seasonal climatology, $P(X)$. Here, $X$ denotes either AR or warm extreme.

## 2.5 Blocking Life Cycle Composites

To characterize the temporal evolution and potential delayed impacts of blocking, we align events at their peak dates (day 0) and examine a 31-day window from day −10 to day +20. The peak date is defined as the day when the maximum LWA within the tracked blocking region attains its highest value over the event's lifetime. We calculate the mean center latitude and longitude of each event over its tracked lifetime and hold them fixed throughout the analysis window. This allows us to sample atmospheric fields before and after blocking onset and decay. At each lag, meridional MSE transport is integrated along each latitude circle. The occurrence frequency of ARs, T2m, and warm-extreme occurrence are averaged over a fixed 60° longitude band. This band approximately corresponds to the mean zonal extent of all detected blocking events and is centered on each event’s mean center longitude.

For compositing, each event is shifted so that its mean center latitude corresponds to a relative latitude of 0°. Anomalies in MSE transport, AR occurrence, and warm-extreme occurrence are calculated relative to seasonal, nonblocking reference profiles that are shifted by the same, event-specific latitude offset. The nonblocking reference excludes days with blocking events in the corresponding hemisphere and season. The resulting profiles are averaged across events within each hemisphere and season. For MSE transport, the composite is mapped back to geographical latitude by adding the mean center latitude across all blocking events. The remaining latitude–lag composites of AR and T2m are presented in relative latitude coordinates, spanning $-30°$ to $+30°$.

# 3 Data

Daily-mean 500-hPa geopotential height and T2m are obtained from ERA5 (Hersbach et al., 2020) to identify blocking and warm extremes, respectively. Blocking is identified from LWA derived from the geopotential height, as described in Section 2.1. ERA5 air temperature, specific humidity, geopotential, meridional wind, and surface pressure are used to calculate MSE transport. All ERA5 fields are regridded to a $1° \times 1°$ latitude–longitude grid.

AR occurrence is taken from the ERA5-based hourly catalogs developed through the Atmospheric River Tracking Method Intercomparison Project (ARTMIP; Shields et al., 2018; Rutz et al., 2019; Collow et al., 2022). Among the eight global products available at $0.25° \times 0.25°$ resolution, we use Guan and Waliser because it provides the longest record (1979–2019), near-global coverage, and a widely used detection framework (Guan & Waliser, 2015; Waliser & Guan, 2017). A grid point is classified as experiencing an AR on a given day if any of its 24 hourly binary tags is nonzero. Thus, days with 1 and 24 tagged hours are treated equally, and multiple AR objects or episodes on the same day are not counted separately.

# 4 Results

## 4.1 Global Modulation of AR and Warm Extreme Occurrence by Blocking

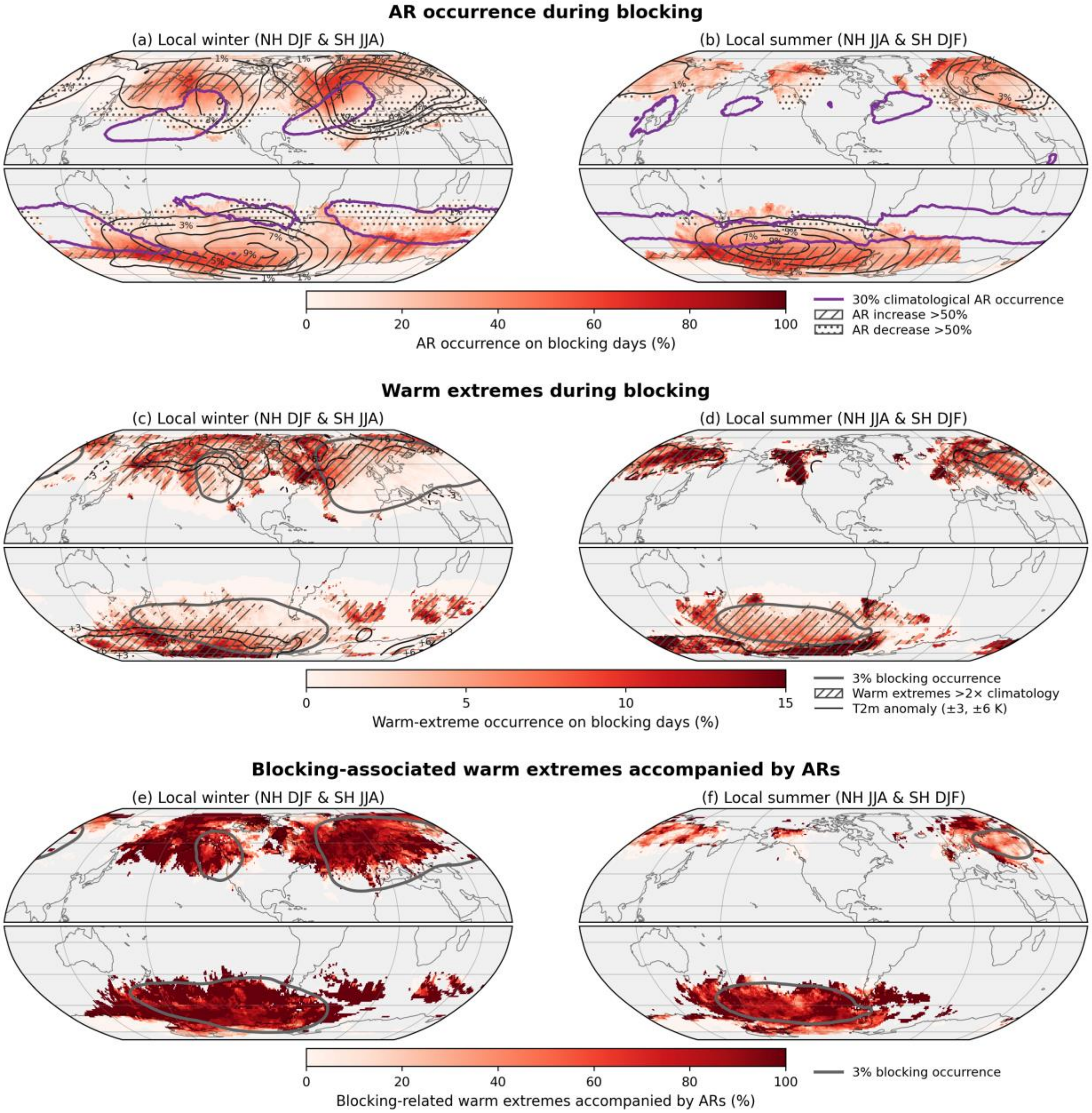

**Figure 1. Global modulation of atmospheric rivers and warm extremes by blocking during 1979–2019.** Left panels show the local winter, combining NH DJF and SH JJA; right panels show the local summer, combining NH JJA and SH DJF. (a, b) Shading shows the frequency of AR occurrence on blocking days. Diagonal hatching and stippling indicate conditional AR frequency changes greater than +50% and less than −50%, respectively. Black contours show blocking frequency at 1%, 3%, 5%, 7%, and 9%. Thick purple contours mark a seasonal climatological AR occurrence frequency of 30%. Grid points with blocking frequency below 0.2% or a climatological AR occurrence below 2% are masked. (c, d) Shading shows the percentage of blocking days with a warm extreme. Diagonal hatching marks regions where the frequency of warm extremes exceeds twice its seasonal climatology. Black contours show the mean T2m anomalies of blocking days at ±3 and ±6 K. (e, f) Shading shows the fraction of blocking-related warm extreme days accompanied by an AR. Thick gray contours in panels c-f mark the seasonal climatological blocking frequency of 3%. The equatorial band from 10°S to 10°N is omitted.

Figures 1a and 1b show AR occurrence frequency during blocking and its relative change from the corresponding seasonal climatology. Blocking changes AR occurrence most strongly over the North Pacific, North Atlantic, and Southern Ocean, where blocks are frequent. In local winter, AR occurrence increases by more than 50% west and poleward of major blocking frequency maxima (hatched regions) and decreases greater than 50% along their equatorward flanks (stippled regions). The NH increase extends across the high-latitude North Pacific, Greenland, and the Arctic, whereas the SH increase is prominent over the South Pacific and toward Antarctica. Local summer retains this poleward-increase and equatorward-decrease pattern, although the NH pattern is weaker and less continuous in space. The SH pattern remains pronounced. Blocking thus shifts the occurrence of ARs poleward. This broad pattern extends regional evidence that blocking redirects AR pathways around anticyclones in the North Pacific and North Atlantic–European sectors (Benedict et al., 2019; Pasquier et al., 2019).

Blocking-related warming and warm extremes occur in many of the high-latitude regions where AR occurrence increases (Figures 1c and 1d). In local winter, blocking-day T2m anomalies exceed +6 K across parts of the high-latitude North Pacific, Greenland, and the Arctic. Warm extremes occur on more than 15% of blocking days in some locations, compared with a seasonal climatological frequency of 1%. In the SH, enhanced warm extremes occur west and poleward of the main South Pacific blocking region, particularly near the Ross Sea. During NH summer, the strongest increases shift toward northern Eurasia and Alaska; the SH summer response remains concentrated within and poleward of its main blocking region.

The spatial association between ARs and warm extremes is reflected in their frequent occurrence on the same blocking days. More than half of blocking-related, warm-extreme days coincide with ARs across substantial parts of the North Pacific, North Atlantic, Europe, and Southern Ocean, with the fraction approaching 100% locally (Figures 1e and 1f). Enhanced poleward water-vapor transport and positive integrated water-vapor anomalies occur in many of these regions (Figure S1). This agreement is consistent with the warm-air transport and increased downward longwave radiation associated with AR moisture and clouds (Ma et al., 2024; Scholz & Lora, 2024). These maps establish where the AR and T2m responses coincide, but co-occurrence alone cannot determine the AR contribution to warming. We therefore examine how energy transport, AR occurrence, and T2m evolve through the blocking life cycle before assessing their relationship across individual events.

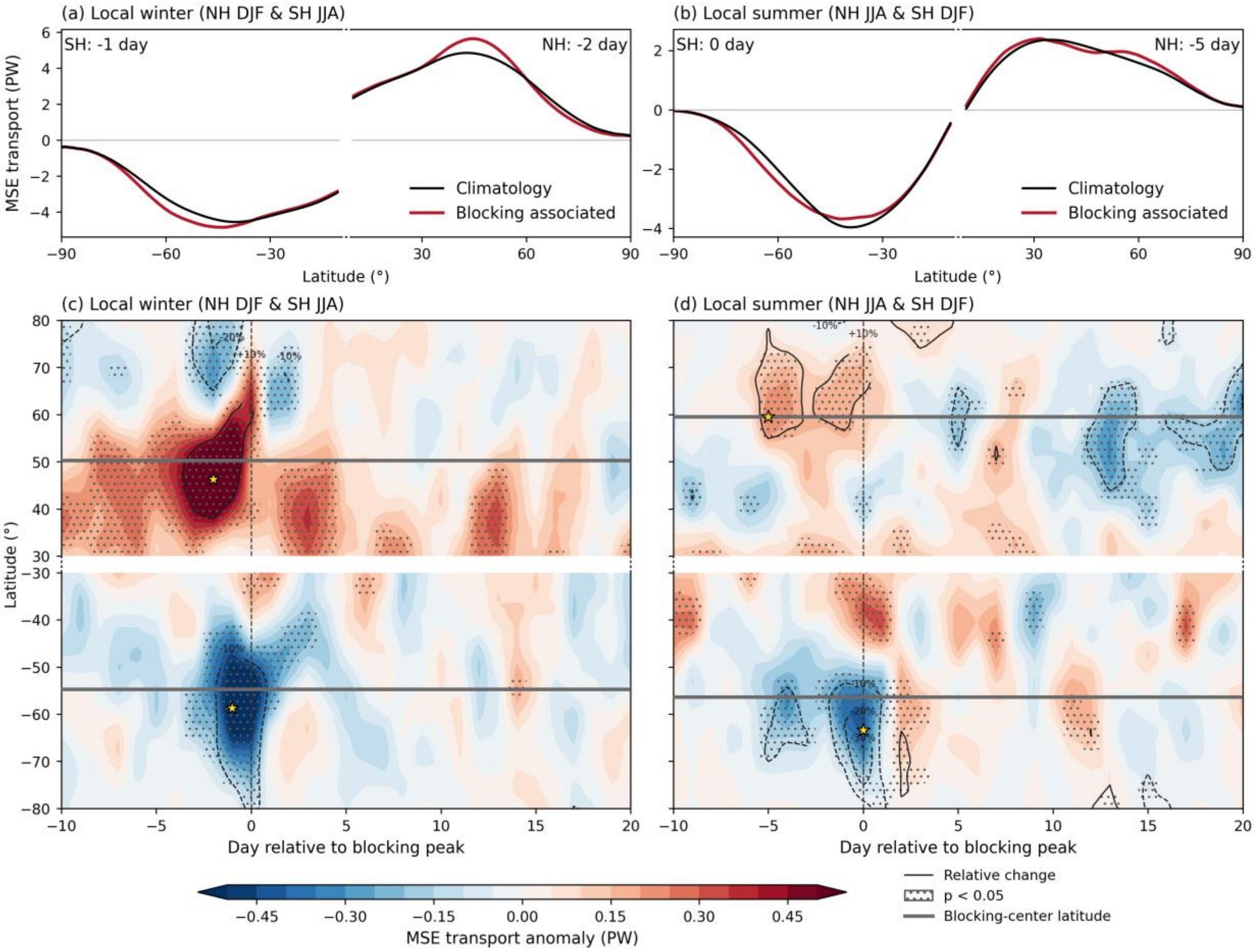

**Figure 2. Blocking peak-aligned evolution of zonally integrated meridional MSE transport during 1979–2019.** (a, b) Latitudinal profiles of the nonblocking climatological MSE transport (black) and the blocking-associated MSE transport (red) at the selected composite maxima for local winter and local summer, respectively. The corresponding maxima are marked by yellow stars in (c) and (d). The NH and SH profiles are selected independently: day −2 and day −1 for local winter, and day −5 and day 0 for local summer. The broken axes omit 10°S-10°N. (c, d) Composite transport anomalies relative to the matched nonblocking climatology (shading; PW). Black contours show relative change, $\Delta\mathrm{MSE}/|\mathrm{MSE}_{\mathrm{clim}}|$, at 10% intervals; negative contours are dashed. Stippling indicates anomalies significantly different from zero at the 0.05 level according to a two-sided Student’s *t* test. Thick gray lines denote the mean blocking-center latitudes for each hemisphere and season. The composites are aligned using the lifetime mean center latitude of each event and mapped back to geographical latitude, as described in Section 2.5.

## 4.2 Energy Transport, ARs, and T2m Through the Blocking Life Cycle

We use moist static energy (MSE) to characterize the atmospheric energy transport changes associated with the AR and T2m patterns in Figure 1. Figures 2a and 2b show the latitudinal profiles of climatological and blocking-assoicated meridional MSE transport at representative time steps. Positive values indicate enhanced northward transport; thus, poleward transport is positive in the NH and negative in the SH. Although blocking is regional, its influence on hemispherically integrated MSE transport is evident in both hemispheres and across seasons, particularly through enhanced poleward MSE transport at mid-to-high latitudes. Regarding the temporal evolution, poleward MSE transport strengthens before the blocking peak (Figures 2c and 2d). In the NH winter, northward transport increases across approximately 30° and 60°N from day −10 to day 0, exceeding 0.5 PW near the mean blocking latitude; the relative increase exceeds 10% over a broad latitude band. In the SH winter, negative anomalies near 45°–75°S likewise indicate strengthened poleward transport from day -3 to day 0. After day 0, the anomalies poleward of the blocking center change sign in both hemispheres, indicating a weakening of poleward transport during block decay. The winter response therefore involves a change in both the magnitude and direction of the anomalous transport over the block’s life cycle. Summer MSE transport anomalies are weaker than their winter counterparts in both hemispheres (Figure 2b). In the NH, poleward transport increases between 60° and 75°N from day −5 to day 0, but the anomaly remains below 0.2 PW. In the SH, it increases near 45°-70°S from day −5 to day +1, with anomalies approaching −0.5 PW. As in winter, poleward transport strengthens during blocking development and weakens during decay. An examination of the three MSE components shows that enhanced poleward MSE transport over and poleward of the blocking center is dominated by sensible and latent energy transport during local winter, but by geopotential energy transport during local summer (Figures S2-S4). The MSE transport changes provide context for the AR redistribution examined next.

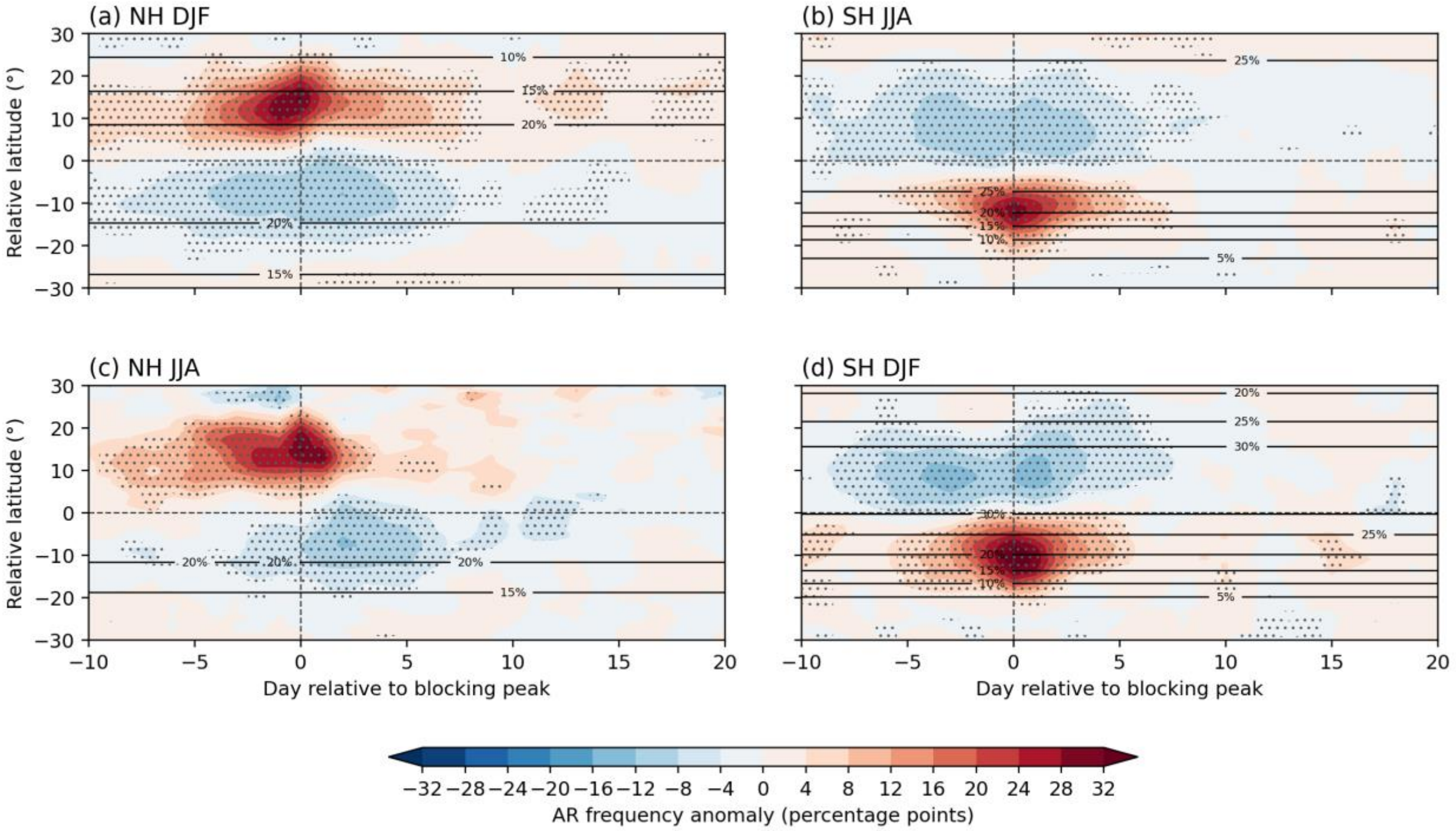

**Figure 3. Evolution of AR occurrence in the blocking region throughout the blocking life cycle.** (a) NH winter, (b) SH winter, (c) NH summer, and (d) SH summer. Shading shows AR-frequency anomalies relative to the matched nonblocking climatology; black contours show that climatology at 5% intervals. Stippling indicates anomalies significantly different from zero at the 0.05 level according to a two-sided Student’s *t* test. See Section 2.5 for details of the compositing procedure.

Figure 3 shows changes in the AR occurrence frequency through the blocking life cycle. During blocking development, enhanced poleward MSE transport (Figure 2) is accompanied by increasing AR occurrence poleward of the blocking center. In local winter (Figures 3a and 3b), positive AR frequency anomalies intensify as blocking approaches maturity and persist during decay. The maximum increase exceeds 30 percentage points, bringing AR occurrence to approximately two to three times the matched nonblocking climatology (black contours). Weaker negative anomalies occur close to the blocking center on its equatorward side. These contrasting anomalies indicate a poleward shift in AR occurrence that persists from day -10 to day 10. A similar pattern is observed during local summer, although the NH response is shorter-lived (Figure 3c), while the SH evolution remains comparable to that in winter (Figure 3d).

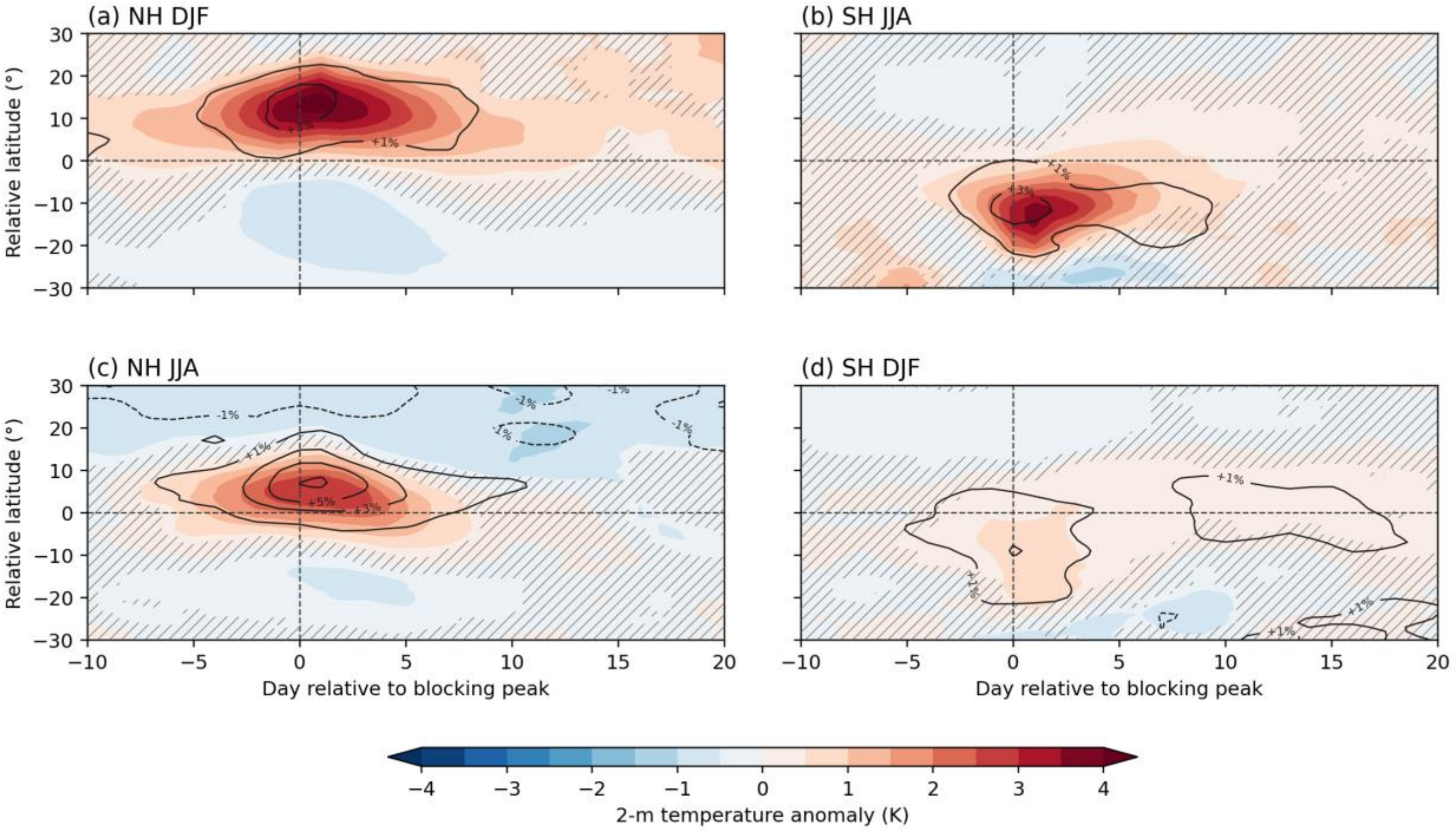

**Figure 4. Evolution of T2m and warm-extreme frequency in the blocking region throughout the blocking life cycle.** (a) NH winter, (b) SH winter, (c) NH summer, and (d) SH summer. Shading shows T2m departures from the matched nonblocking climatology (K). Black contours show warm-extreme frequency anomalies (percentage points). Gray slash hatching marks T2m anomalies that are not significant at the 0.05 level.

The poleward increase in AR occurrence is accompanied by high-latitude warming (Figure 4). During local winter (Figures 4a and 4b), positive T2m anomalies emerge around day -5, exceed +4 K shortly after blocking maturity, and remain pronounced for more than 10 days into the decay phase. The frequency of warm extremes increases by more than 3 percentage points in the same latitude band around the blocking peak, reaching more than four times its climatological frequency of 1%. Weak cooling occurs farther equatorward. A similar meridional structure is observed during local summer (Figures 4c and 4d), although the warming is weaker. Nevertheless, near the blocking peak, warm-extreme frequency anomalies poleward of the blocking center exceed 5 and 3 percentage points in the NH and SH, respectively.

Unlike the MSE transport and AR occurrence anomalies, which generally peak before blocking maturity, the T2m anomalies peak afterward and persist for a longer period. This temporal lag suggests a delayed temperature response to earlier changes in MSE transport and AR activity (Figures 2-4), consistent with regional studies of warm and moist intrusions steered toward the Arctic by blocking (Binder et al., 2017; You et al., 2022). The transient warming exceeding 4 K is comparable in magnitude to, and locally larger than, the approximately 3-5 K of Arctic warming accumulated over the past four decades (Box et al., 2019; Zhang et al., 2021; Rantanen et al., 2022).

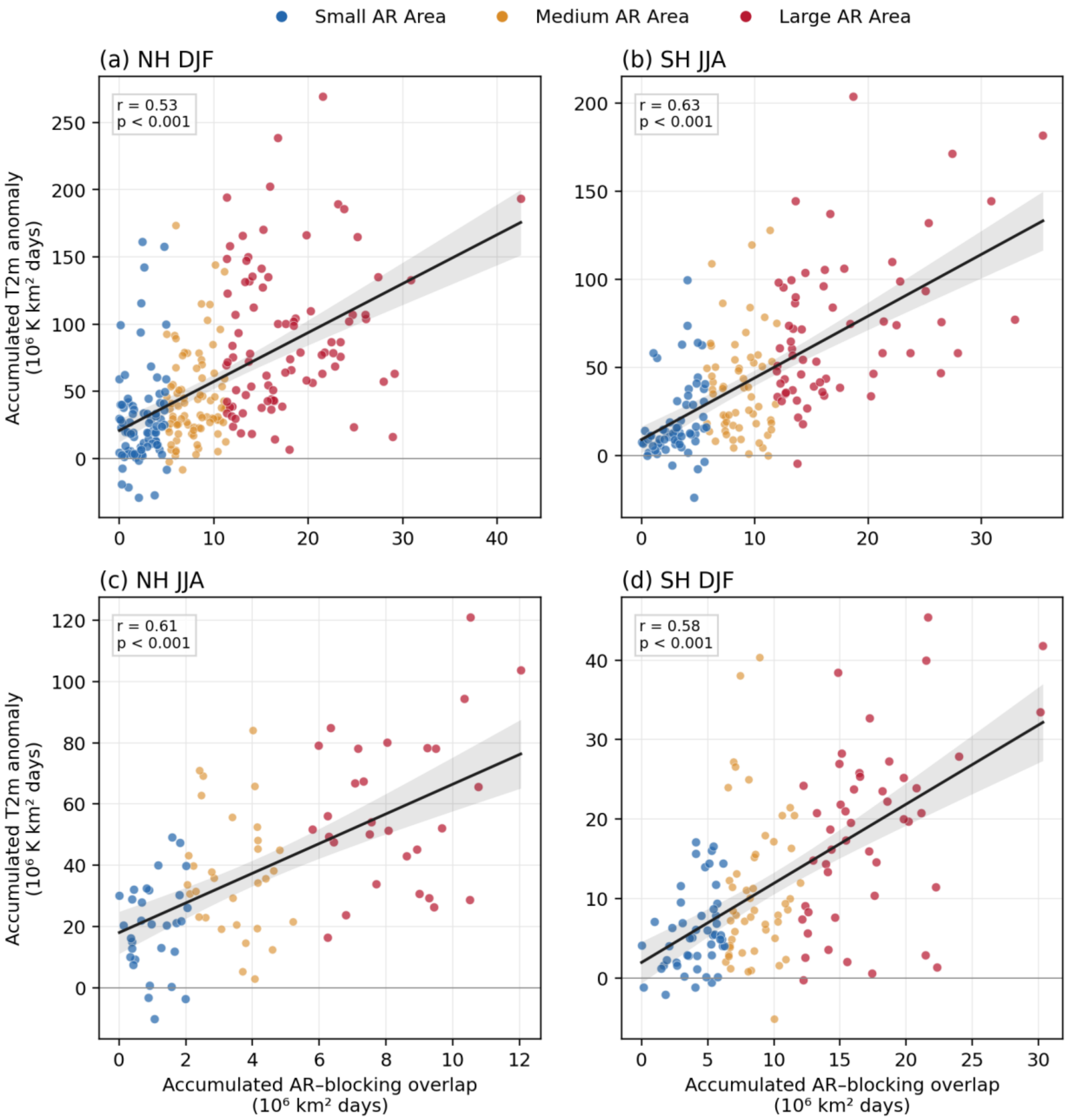

**Figure 5. Relationship between AR–blocking overlap and blocking-associated T2m anomalies during 1979–2019.** (a) NH winter, (b) SH winter, (c) NH summer, and (d) SH summer. Each point represents one blocking event. The horizontal axis shows the AR area within the evolving blocking footprint, accumulated over days −3 to +3 ($10^6$ $km^2$ days). The vertical axis shows the T2m anomaly accumulated over the intersection of the blocking footprint with a fixed sector extending ±30° longitude and 20° poleward of the event’s lifetime-mean center, then accumulated over the same days ($10^6$ K $km^2$ days). Point colors distinguish small-, medium-, and large-overlap terciles within each hemisphere and season. Black lines show linear least-squares fits, and gray bands indicate 95% confidence intervals for the fitted mean. Annotations give

Pearson’s correlation coefficient and its two-sided $p$ value. Note that both the horizontal and vertical axis ranges vary among panels.

## 4.3 Poleward Warming Increases with Accumulated-AR Area During Blocking

The preceding results show that enhanced AR occurrence and poleward warming exhibit similar spatial patterns during blocking. In particular, the frequent co-occurrence of ARs and warm extremes (Figures 1e and 1f) suggests a close relationship between AR activity and blocking-related warming. This raises the question of whether blocking events with greater AR overlap are associated with stronger warming. To quantify this relationship, we calculate two accumulated metrics for each blocking event over days −3 to +3. The first is the AR area overlapping the evolving blocking footprint, integrated over time ($10^6$ $km^2$ days). The second is the T2m anomaly spatially integrated over the intersection of the evolving blocking footprint and a fixed poleward sector extending ±30° longitude and 20° poleward of the event's lifetime-mean center, and then accumulated over the same period ($10^6$ K $km^2$ days). The accumulated metrics characterize the overall AR exposure and warming associated with each blocking event.

The two accumulated metrics are positively correlated across individual blocking events in each hemisphere and season (Figure 5). The correlations are 0.53 in NH winter, 0.63 in SH winter, 0.61 in NH summer, and 0.58 in SH summer; all are statistically significant. These robust positive correlations extend the spatial co-occurrence results by showing that blocking events with greater AR overlap also tend to exhibit stronger polar warming. Because both metrics depend on spatial extent and temporal accumulation, their relatively high correlations may partly reflect this shared dependence rather than warming intensity alone. To assess the sensitivity of this relationship to spatial and temporal accumulation, we also examine the corresponding mean AR overlap and mean T2m anomalies. Although the correlations are reduced (0.15-0.37), they remain statistically significant in all four hemisphere–season combinations (Figure S5), indicating that the positive relationship is not solely attributable to their shared area dependence. This association is consistent with previous studies highlighting the roles of warm and moist intrusions in Arctic warming, including enhanced poleward heat transport and moisture-related radiative effects (Binder et al., 2017; You et al., 2022; Ma et al., 2024; Scholz & Lora, 2024; Zhai et al., 2026).

To further examine this relationship throughout the blocking life cycle, we rank events separately within each hemisphere and season by their accumulated AR-blocking overlap and divide them into three approximately equal groups: small, medium, and large overlap. Figure 6 shows composites of T2m anomalies and warm-extreme frequency anomalies for these groups during NH and SH winter. Large-overlap events exhibit stronger and more persistent poleward warming, accompanied by larger warm-extreme frequency anomalies, than small-overlap events. Mean peak warming increases from 3.5 K in the small-overlap group to 6 K in the large-overlap group in the NH, and from 2.5 K to 6 K in the SH. Despite these amplitude differences, the latitude-lag structure of the warming remains broadly similar across the three groups, with no systematic reversal in the sign of the temperature anomalies. This suggests that AR overlap primarily modulates the magnitude, rather than the spatial-temporal organization, of blocking-associated warming. Repeating the tercile classification using mean AR overlap produces similar composite warming patterns to those obtained using accumulated AR overlap, further demonstrating that the results are insensitive to the choice of metric (Figure S6). Similar relationships are observed during summer (Figure S7). Overall, greater AR-blocking overlap is associated with stronger high-latitude warming, although the substantial scatter in Figure 5 suggests that other blocking-related processes, including suface energy exchanges, subsidence-related adiabatic heating, and transient eddy activity, may contribute to event-to-event variability. Figure 7 schematically summarizes these relationships, illustrating how blocking redirects ARs and associated warm, moist air toward higher latitudes, with greater AR-blocking overlap accompanying stronger and more extensive poleward warming.

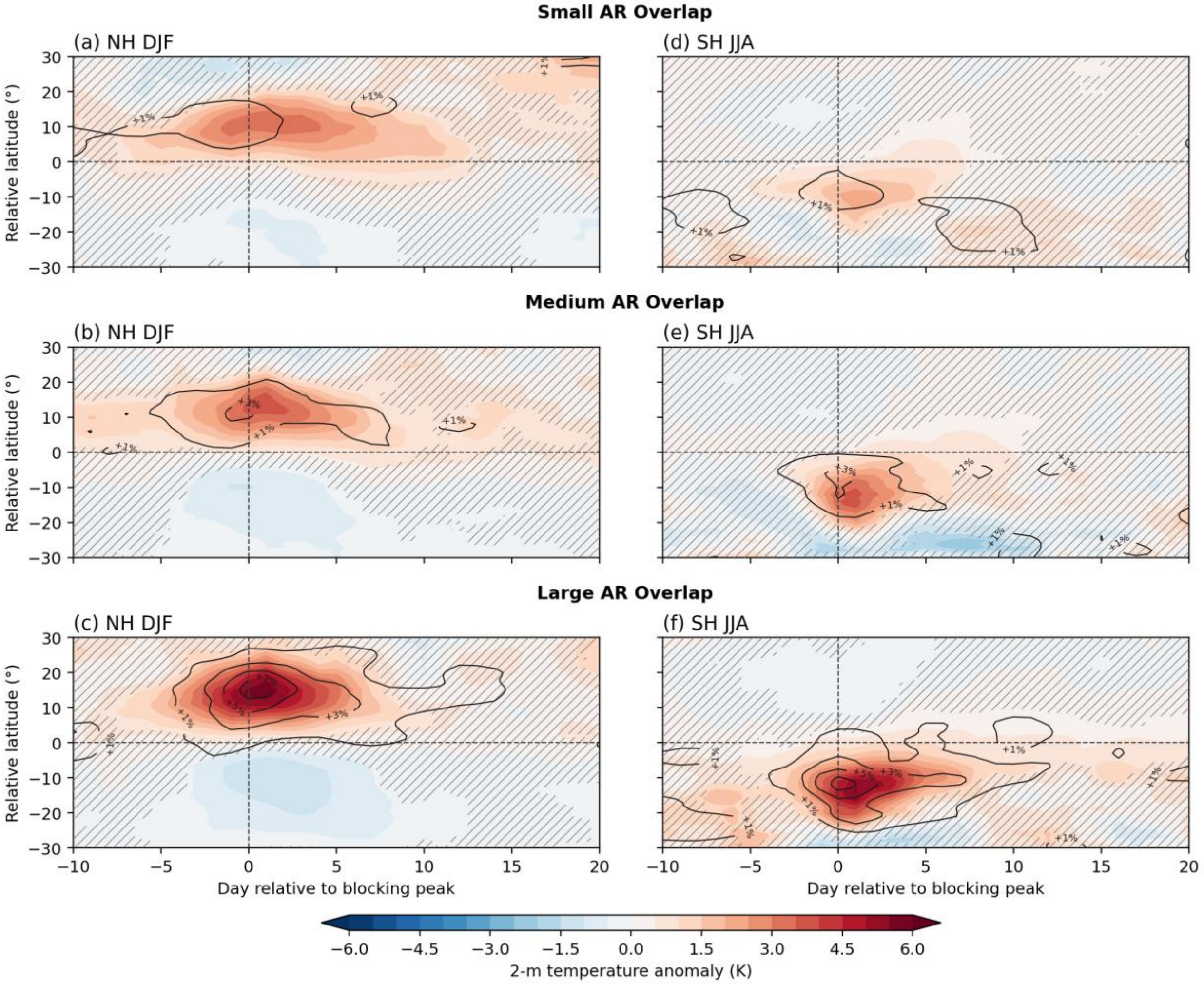

**Figure 6. Evolution of T2m and warm-extreme frequency in the blocking region throughout the blocking life cycle, stratified by AR–blocking overlap.** As in Figure 4, but columns show NH winter (a-c) and SH winter (d-f), and rows show small-, medium-, and large-overlap terciles, respectively.

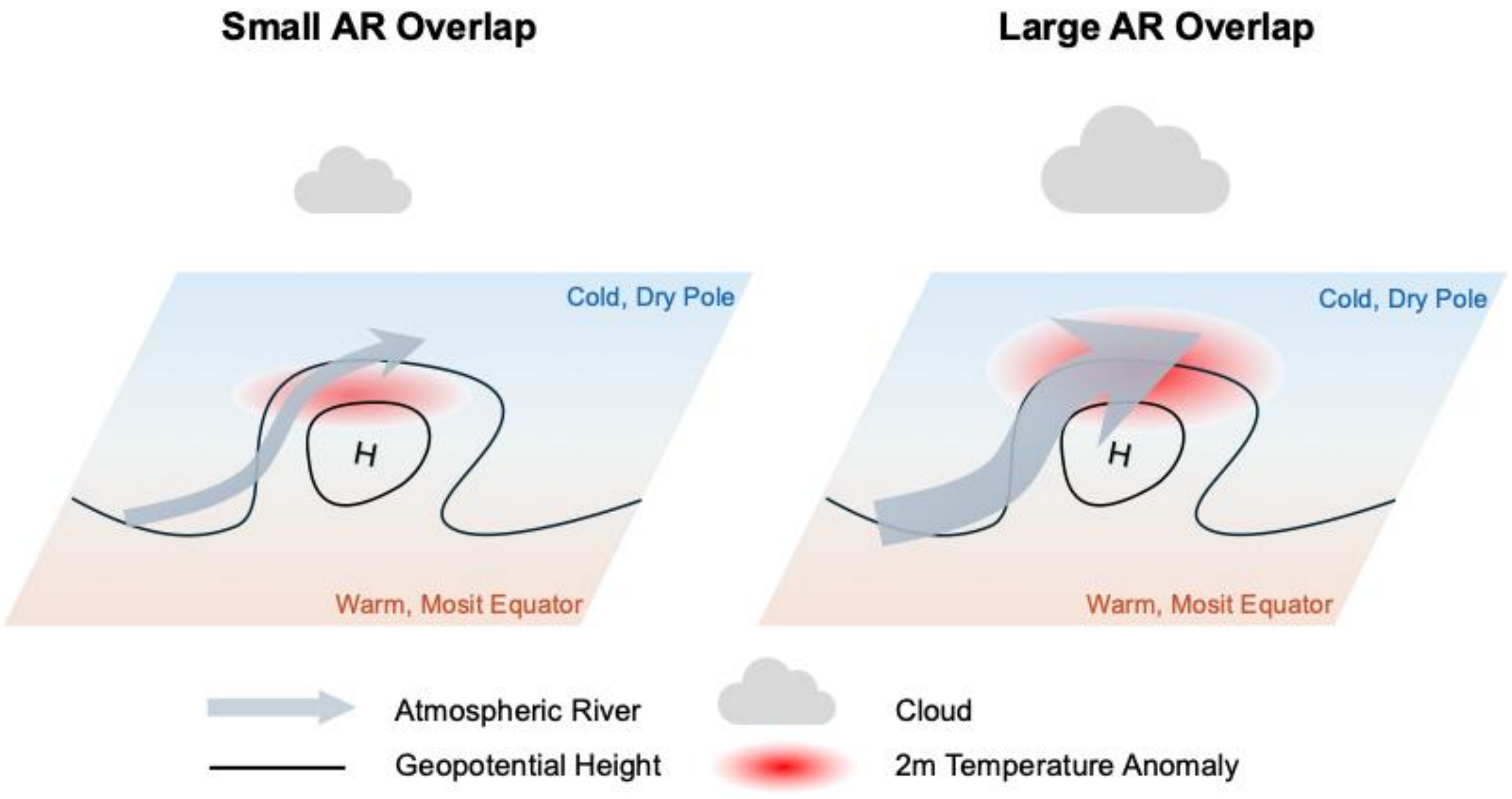

**Figure 7. Schematic of blocking-associated polar warming under small and large AR overlap.** Black contours depict geopotential height, with H marking the blocking high. Gray arrows represent atmospheric rivers transporting warm, moist air toward higher latitudes, and gray cloud symbols indicate associated cloudiness. Red shading denotes positive T2m anomalies on the poleward side of the blocking. Larger AR-blocking overlap is associated with more extensive cloudiness and stronger, broader warming. The background gradient indicates the equator-to-pole temperature and moisture contrast.

## 5 Conclusions

Our results reveal a systematic poleward redistribution of atmospheric rivers (ARs) by blocking across both hemispheres and seasons. AR frequency increases by more than 50% poleward of the main blocking regions and decreases by more than 50% equatorward relative to seasonal climatology. The poleward shift in AR occurrence is accompanied by substantial high-latitude warming and increased warm extremes, particularly over the North Pacific, North Atlantic, and Southern Ocean. Blocking therefore does more than produce temperature anomalies near its center; it reorganizes AR activity across a broad latitude range and has a temperature footprint extending toward the poles.

The blocking life-cycle composites further reveal a temporal separation between enhanced poleward energy transport, AR occurrence, and the subsequent temperature response. Poleward moist static energy (MSE) transport strengthens during blocking development, with winter anomalies exceeding 0.5 PW. AR occurrence increases poleward of the blocking center and reaches approximately two to three times the nonblocking climatology around the peak date. During winter, surface air temperature anomalies exceed 4 K, and warm-extreme frequency reaches more than four times its climatology value. Unlike MSE transport and AR occurrence anomalies, which generally peak before blocking maturity, temperature anomalies peak afterward and persist longer, suggesting delayed warming response to earlier heat and moisture transport changes.

The magnitude of poleward warming varies considerably among individual blocking events and is closely associated with accumulated AR-blocking overlap. Across both hemispheres and seasons, accumulated AR-blocking overlap is positively correlated with accumulated temperature anomalies in the poleward sector ($r$ = 0.53-0.63). During winter, mean peak warming increases from 3.5 K in the small-overlap group to 6 K in the large-overlap group in the NH, and from 2.5 K to 6 K in the SH. These findings, summarized schematically in Figure 7, suggest that greater AR overlap is associated with stronger and more persistent poleward warming, potentially through enhanced warm-air transport and moisture-related radiative effects (Binder et al., 2017; You et al., 2022; Ma et al., 2024; Scholz & Lora, 2024; Zhai et al., 2026). The interaction can also operate in the opposite direction: in East Antarctica, latent heat release within an AR can reinforce the downstream ridge and help sustain blocking after the AR dissipates (Wille et al., 2024). However, the observed correlations do not isolate the contribution of ARs from other blocking-related processes, including subsidence-induced adiabatic warming, surface energy exchanges, and transient eddy activity. The tendency for AR activity and poleward MSE transport to precede peak surface warming also suggests potential implications for subseasonal prediction. However, whether AR anomalies provide predictive information beyond the evolving large-scale circulation and pre-existing thermal conditions remains unclear. Evaluating how forecast systems represent the coupled evolution of blocking, ARs, and high-latitude temperature may help identify sources of predictability and forecast errors in polar warm extremes.

## Acknowledgments

The research is funded by NOAA award NA24OARX431C0054-T1-01.

## Availability Statement

ERA5 global geopotential height, temperature, specific humidity, meridional wind, surface pressure and surface temperature data are publicly available from the Copernicus Climate Change Service (C3S) Climate Data Store (Copernicus Climate Change Service, 2023) at https://doi.org/10.24381/cds.143582cf.

The ARTMIP Tier 2 reanalysis dataset is available from the NSF NCAR Geoscience Data Exchange (Shields et al., 2022) at https://doi.org/10.26024/rawv-yx53.

Codes are available in the open repository (Zhao, 2026) at https://zenodo.org/uploads/22136536.

## Conflict of Interest Disclosure

The authors declare there are no conflicts of interest for this manuscript.

# Supporting Information for

# Atmospheric blocking steers atmospheric rivers poleward and fuels polar warm extremes

Yuan-Bing Zhao[1], Lei Wang[1], and Michael Battalio[2]

[1]Purdue University, West Lafayette, IN USA.

[2]Yale University; New Haven, CT USA.

## Text S1. Local Wave Activity Based Blocking Detection

Blocking events are detected using local wave activity (LWA) based on daily 500-hPa geopotential height, Z500. LWA measures the finite-amplitude displacement of atmospheric flow contours from a reference latitude and is therefore well suited for identifying large, coherent wave anomalies such as atmospheric blocking. Although Z500 is not a materially conserved quantity, Z500-based LWA has been widely used as an objective diagnostic for blocking-like large-scale wave disturbances (Liu & Wang, 2025).

Let $Z(\lambda, \varphi, t)$ denote daily Z500, where $\lambda$, $\varphi$, and $t$ are longitude, latitude, and time. For each equivalent latitude $\varphi_e$, a reference contour value $Z_e(\varphi_e, t)$ is defined using equal-area mapping: the area poleward of the contour $Z = Z_e$ is equal to the area poleward of the latitude circle $\varphi_e$. The local departure from this reference state is

$$Z'(\lambda, \varphi, t; \varphi_e) = Z(\lambda, \varphi, t) - Z_e(\varphi_e, t).$$

The Z500-based anticyclonic LWA for the Northern Hemisphere is then defined as

$$A(\lambda, \varphi_e, t) = \frac{a}{\cos \varphi_e} \int_{\varphi \ge \varphi_e, Z' \ge 0} Z' \cos \varphi \, d\varphi$$

where a is Earth's radius. $A$ is a non-negative quantity associated with poleward intrusions of high-Z500 air; larger values indicate stronger finite-amplitude waviness. For the Southern Hemisphere, the sign convention is adjusted because the meridional ordering of reference contours is reversed. This ensures that poleward and equatorward contour displacements are treated consistently in both hemispheres, and that positive $A$ always measures the amplitude of large-scale wave activity rather than reflecting the sign convention of latitude.

Candidate blocking systems are identified from the anticyclonic LWA field. For each day and longitude, we first calculate the maximum LWA over latitude within the target hemisphere,

$$A_{max}(\lambda, t) \;=\; \max_{\varphi \in H} A(\lambda, \varphi, t),$$

where $H$ denotes the hemisphere considered. The blocking threshold is then defined as the median of this longitude–time distribution,

$$A_0 \;=\; \underset{\lambda,t}{\text{median}}\, [A_{max}(\lambda, t)].$$

Daily grid points satisfying $A(\lambda, \varphi, t) \geq A_0$ are identified as active wave-activity points. Connected active regions are treated as candidate block-shaped objects. The longitudinal periodic boundary is accounted for, so objects crossing the dateline are not artificially split.

For each candidate object, the blocking center is defined as the grid point where LWA reaches its maximum within the object. The zonal size of the object is defined as its maximum longitudinal extent, $L$. Only objects with $L \geq 15°$ are retained. This criterion removes small transient wave disturbances and keeps only systems with a horizontal scale consistent with atmospheric blocking.

Objects are then tracked from one day to the next. A candidate object on day $t + 1$ is linked to an object on day $t$ if the displacement of its center is smaller than $|\Delta\lambda| < 18°$, $|\Delta\varphi| < 13.5°$. After the daily objects are linked into trajectories, the duration of each event is defined as the number of consecutive days for which the tracked object persists. Only events lasting at least five consecutive days are classified as blocking events. Thus, the final blocking events are large-amplitude, spatially coherent and persistent LWA objects that exceed the fixed hemispheric threshold, have a zonal width of at least 15°, and evolve continuously under the prescribed displacement criteria.

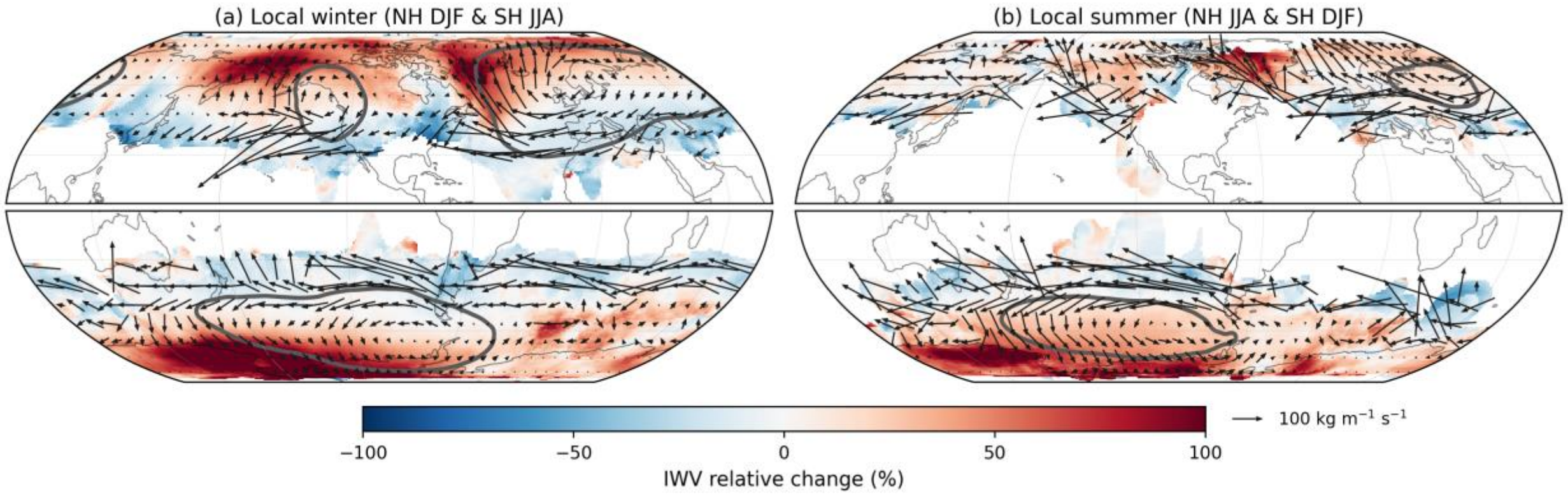

**Figure S1. Blocking-associated integrated water vapor and moisture transport during 1979–2019.** (a) Local winter, combining NH DJF and SH JJA, and (b) local summer, combining NH JJA and SH DJF. Shading shows the integrated water-vapor anomaly relative to the corresponding seasonal climatology (%), and vectors show anomalous vertically integrated water-vapor transport; the reference vector is 100 kg $m^{-1}$ $s^{-1}$. Thick gray contours mark a blocking frequency of 3%. The equatorial band from 10°S to 10°N is omitted. The column-integrated water vapor and water vapor transport are obtained from ARTMIP (Shields et al., 2018; Collow et al., 2022).

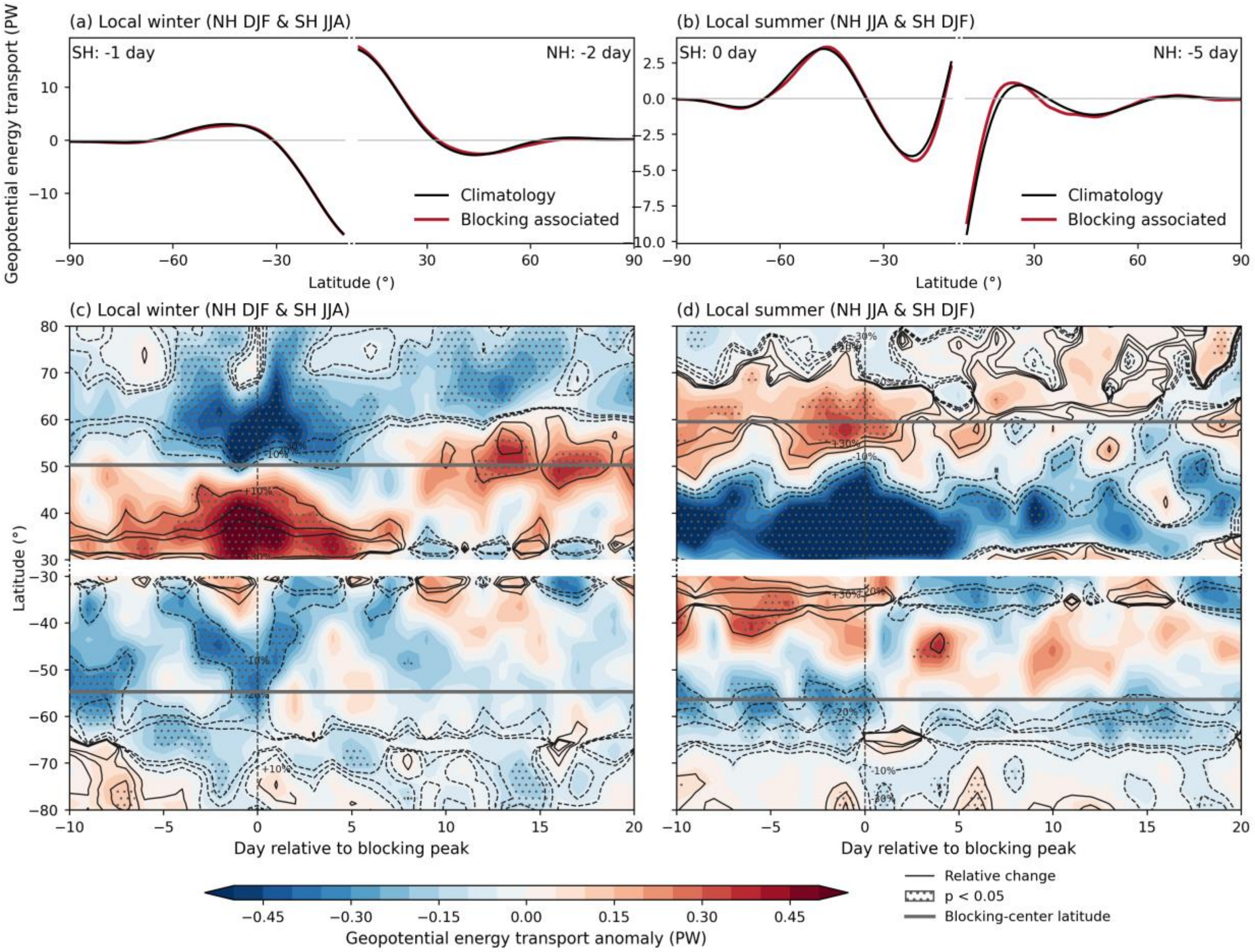

**Figure S2. Geopotential energy transport.** Same as Figure 2, but for geopotential energy transport.

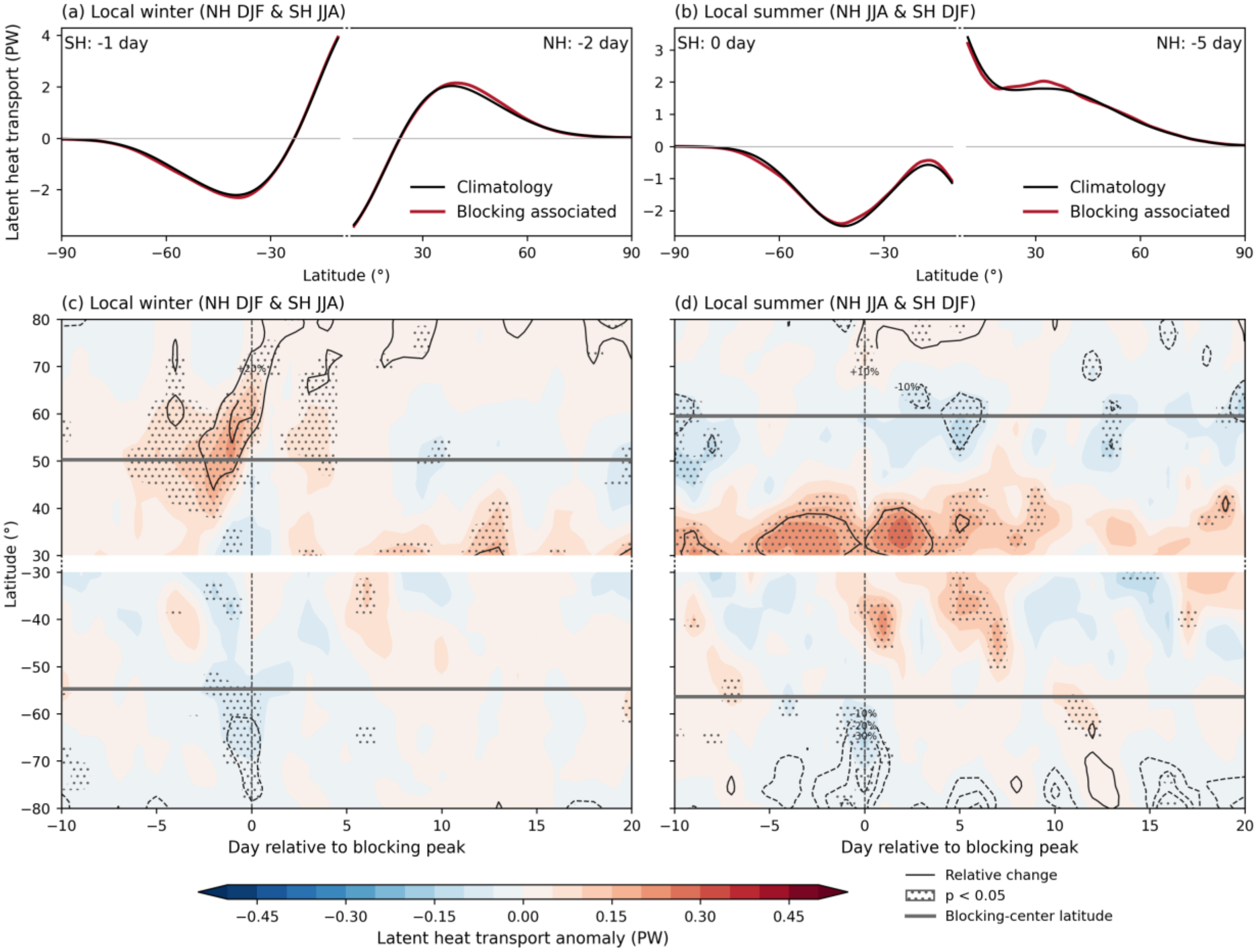

**Figure S3. Latent heat transport.** Same as Figure 2, but for latent heat transport.

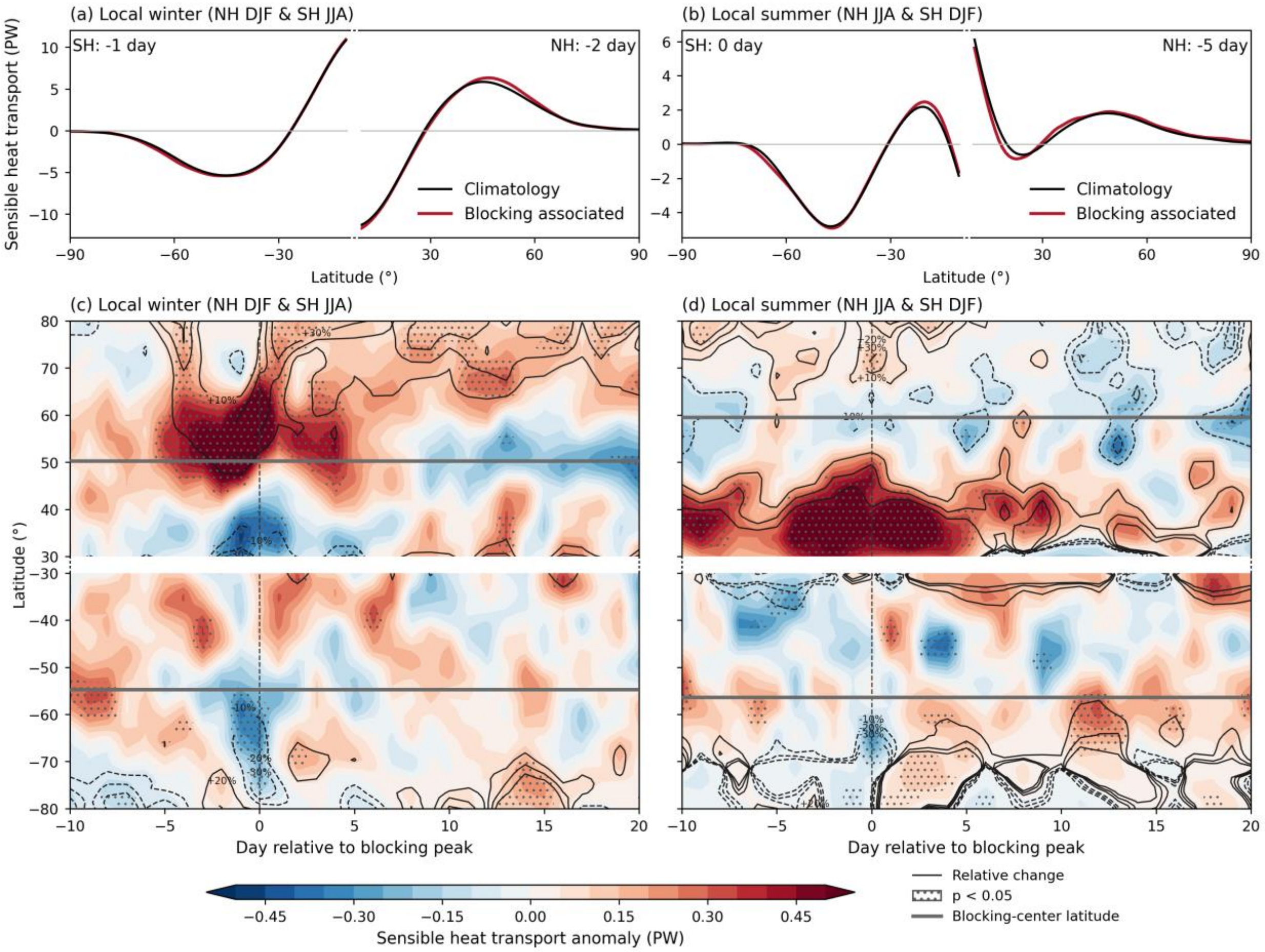

**Figure S4. Sensible heat transport.** Same as Figure 2, but for sensible heat transport.

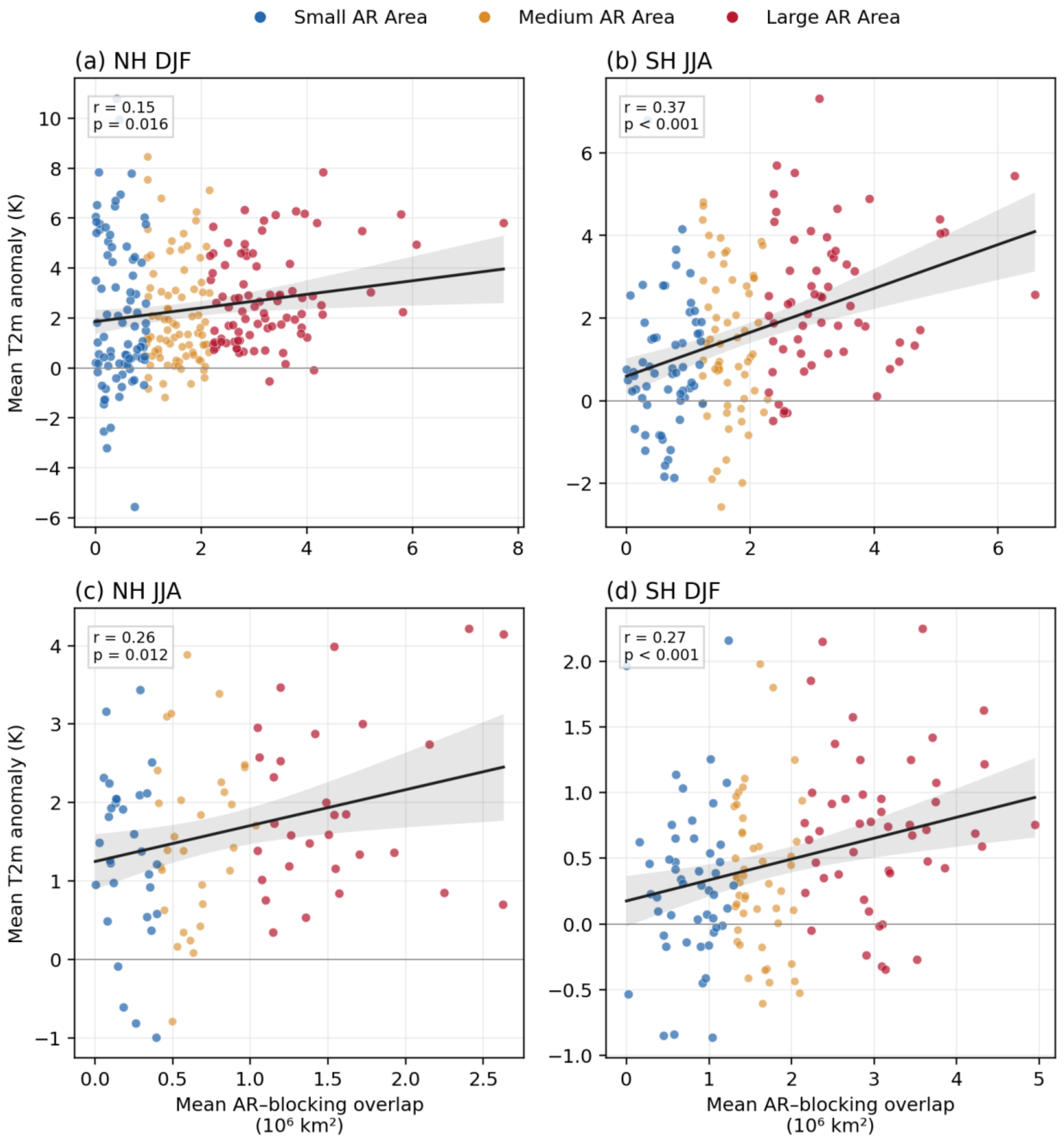

**Figure S5.** Same as Figure 5, but for the relationship between mean T2m anomaly and mean daily AR-blocking overlap over days -3 to +3. Small-, medium-, and large-overlap groups are defined from terciles of mean AR-blocking overlap within each hemisphere and season.

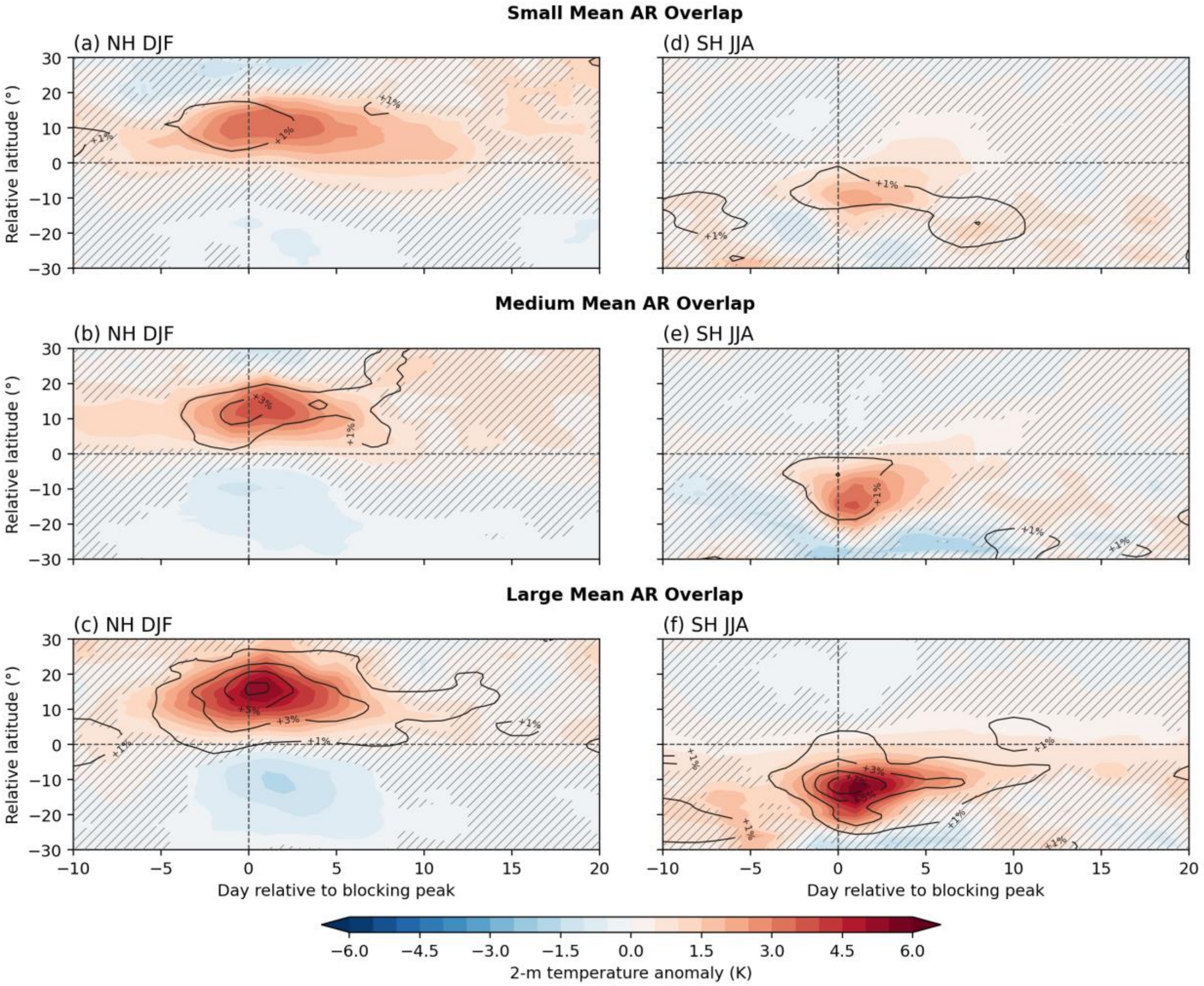

**Figure S6.** Same as Figure 6, but with blocking events grouped by terciles of mean daily AR–blocking overlap.

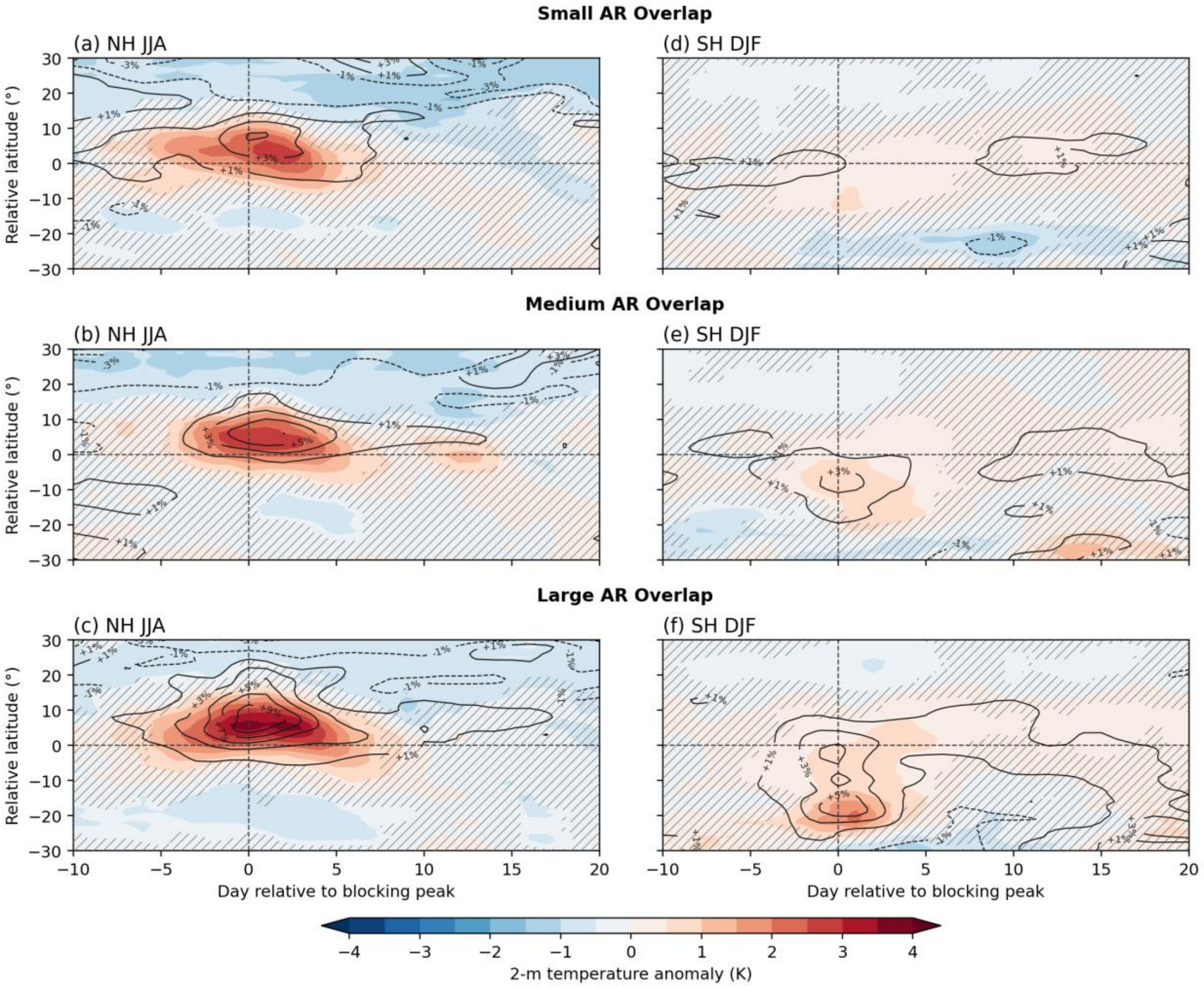

**Figure S7.** Same as Figure 6, but for NH and SH summer.